\documentclass[conference]{IEEEtran}
\IEEEoverridecommandlockouts
\usepackage{cite}
\usepackage{amsmath,amssymb,amsfonts}
\usepackage{algorithmic}
\usepackage{graphicx}
\usepackage{textcomp}
\usepackage{xcolor}
\usepackage{verbatim}

\def\BibTeX{{\rm B\kern-.05em{\sc i\kern-.025em b}\kern-.08em
		T\kern-.1667em\lower.7ex\hbox{E}\kern-.125emX}}
\begin{document}
	
	\title{Survey on FPGAs in Medical Radiology Applications: Challenges, Architectures and Programming Models}
	
	    \author{\IEEEauthorblockN{Daniele Passaretti\textsuperscript{1,2}, Jan Moritz Joseph\textsuperscript{1}, Thilo Pionteck\textsuperscript{1}}
	            \textit{\textsuperscript{1}Otto von Guericke University Magdeburg},
	            \textit{\textsuperscript{2}Research Campus STIMULATE}, Magdeburg, Germany \\
	            daniele.passaretti@ovgu.de, jan.joseph@ovgu.de, thilo.pionteck@ovgu.de}
	        
	
	\maketitle

	\begingroup
	\renewcommand{\thefootnote}{}
	\footnotetext{%
		\textit{This paper has been accepted at the
			2019 International Conference on Field-Programmable Technology (ICFPT).}
		
		\par\smallskip
		\noindent
		\copyright\ 2019 IEEE. Personal use of this material is permitted.
		Permission from IEEE must be obtained for all other uses,
		in any current or future media, including reprinting/republishing
		this material for advertising or promotional purposes,
		creating new collective works, for resale or redistribution
		to servers or lists, or reuse of any copyrighted component
		of this work in other works.
	}
	\endgroup

	\begin{abstract}
		This paper provides a survey on hardware architectures and programming models for FPGAs in medical radiology applications. 
		This area imposes many challenging constraints on the underlying hardware platform that can be solved best by FPGAs: hard real-time, low latency inter-device communication, safety, huge data volume, and on-the-fly image processing tasks.
		We consider these aspects from the application as well as from the FPGA design perspective and provide a definition and classification of the most relevant challenges, trends, and requirements.
		Therefore, we analyse different application scenarios ranging from basic \textit{Computed Tomography} (CT) to modern \textit{Interventional Radiology} systems. 
		The main focus of our work lies on CT appliances. Finally, we discuss trends of architectures solutions and programming models in these complex systems. By means of this systematic literature survey, we derive an architectural model from real-time, patient and application constraints for hardware design and system engineering tasks.

	\end{abstract}
	
	
	\section{Introduction}

	The relevance of FPGAs for many application areas has boosted in the last two decades. 
	This evolution opens novel perspectives and opportunities for many tasks and applications, e.g. real-time and data processing for Medical and Radiology Appliances.
	In this survey, we explore the challenges, solutions and trends in the Clinical Radiology applications from hardware architectural perspective, based on the different medical techniques. Furthermore, we combined the hardware design and the medical perspective from system point of view.
	
\begin{figure}
		\centering
		\includegraphics[width=1\linewidth]{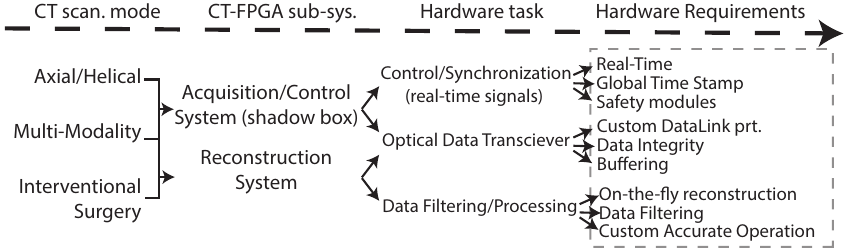}
		\caption{Tasks in CT applications and their impact on hardware requirements}
		\label{fig:01schema}
	\end{figure}

	Computed Tomography (CT) is one of the most common medical radiology technique; it is a \textit{non-invasive} procedure for 2D/3D images of the patient's internal organs \cite{b2}.
	CTs can be used in different scanning modes: \textit{axial/helical}, 
	\textit{multi-modality} 
	and \textit{interventional}.
	These modalities lead to different hardware requirements, as shown in Fig. \ref{fig:01schema}.
	We focus on Computed Tomography appliances because their diverse application scenarios (e.g.\ C-arm, Helical CT and Mammography) all rely on the same hardware design methodology, tasks, sub-systems blocks and inter-component communication infrastructure.
	They are a perfect showcase to understand general radiology problems from system and hardware designer prospective. CTs can be represented as a "complex system" that respond to the following applications: on-the-fly image reconstruction, high-throughput data and communication between components. 
	These tasks are all under strict safety requirements \cite{dm41}.
	
	We associate, as shown in Fig.~\ref{fig:01schema} the medical techniques to the related hardware requirements and parameters. Furthermore, we provide a vertical classification on FPGAs for CT system. For each application, we define challenges and trends devoted to improving the total system performance. Based on this, we derive an architecture model. 
	As shown in Fig. \ref{fig:01schema}, the medical applications and FPGA sub-systems lead the different hardware requirements that are strictly depended by CT scanning mode. 
	The integration and implementation of these different tasks on FPGAs are supported by the new hardware design methods and programming languages. These design methods range from schematics either HDLs or IP blocks, over HLS to OpenCL. We report in Sec. \ref{sect5} the usage in the state-of-the-art for different tasks and scopes. 
	
	
	The rest of the paper is organized as follows: Sec. II-III introduce radiology appliances and the classification of hardware design requirements for FPGAs, with the different CT scanning modalities. Sec. IV provides our FPGA architecture model for CT. In the Sec. V, we discuss different FPGA architecture solutions proposed in the literature, related to the different CT techniques, challenges, and trends.

	\section{Background: Computed Tomography} \label{BackCT}
\begin{figure}[h!]
		\centering
		\includegraphics[width=0.85\linewidth]{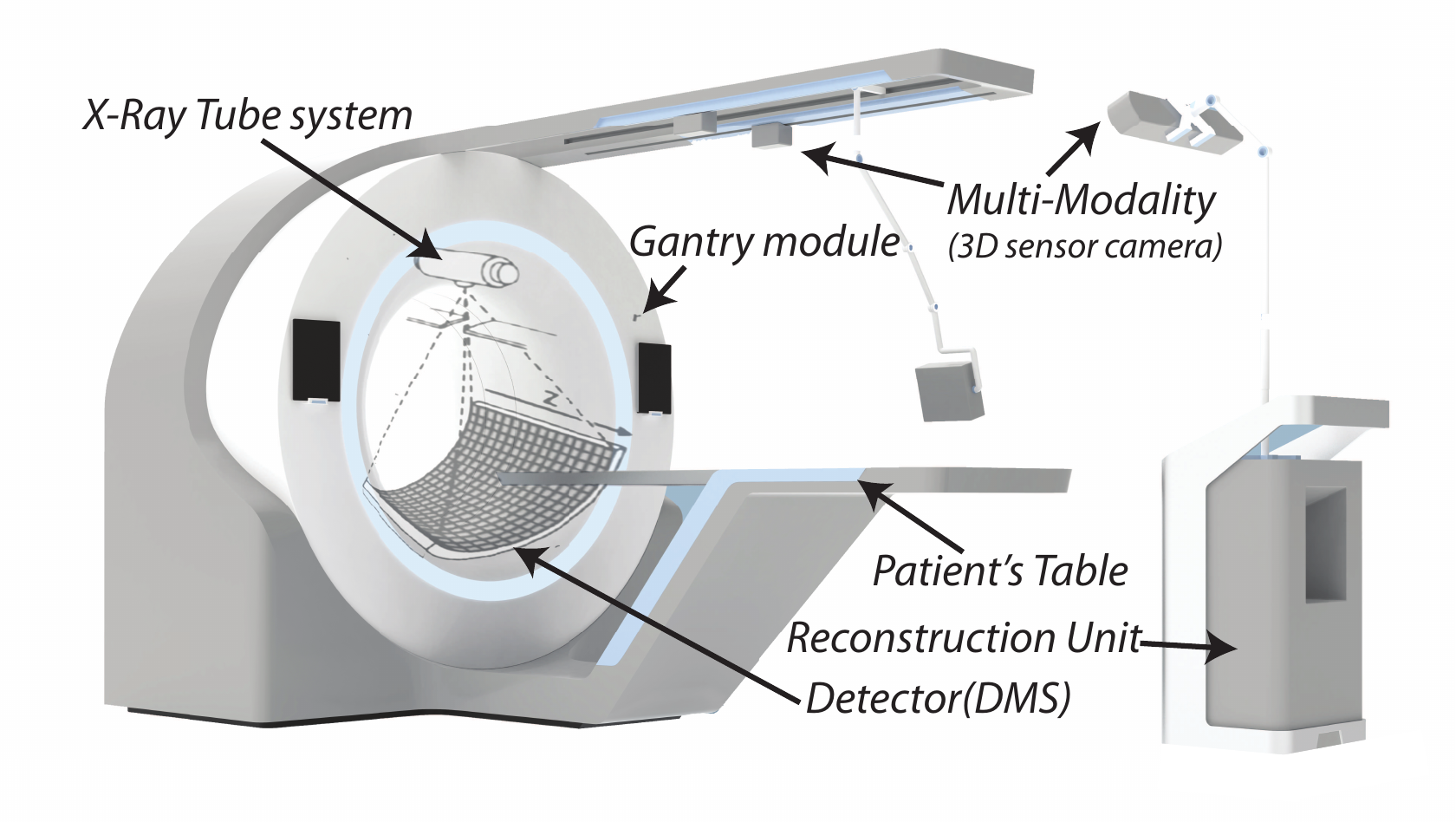}
		\caption{Computed Tomography Appliance}
		\label{fig:bnr-ct-pic-sp}
		\vspace{-5mm}
	\end{figure}

	In this section, we briefly describe the main components inside CT appliances \cite{b3}.
	They are, as shown in Fig. \ref{fig:bnr-ct-pic-sp}: detectors' array system (DMS), an x-ray tube system, a gantry module, a patient's table, collimators and an image reconstruction unit. 
	
	The gantry is a mounted framework that surrounds the patient. It houses the DMS, the X-ray tube system and the collimators; the communication between these components and the others is based on slip-ring technology. This is an electromechanical device consisting of concentric circular rings, parallel to the gantry axis. From both sides of the gantry transmitters and receivers are connected via brushes to these rings, allowing an electrical connection between rotating and stationary side. The X-ray tube system is the X-ray source, which illuminates the detectors. The DMS is a multi-array of detectors (i.e. sensors) that are able to acquire the different X-ray intensities, convert the data, and collect them for sending to a computer for reconstruction. During the acquisition, a gantry can rotate typically with a frequency of $\sim$170 rpm, and the detector can produce thousands of projections (shots) of the patient per round. 
	When the system is started, the patient's table is moved inside the gantry. All these components must be synchronised and updated in real-time.
	

	\section{Medical and Hardware Challenges} \label{SecHardReq}
	Over the last 30 years, progress in imaging hardware allowed physicians to advance from a 2D film radiology-report to a 3D CT image. 
	Furthermore, due to hardware progress, the time for a single acquisition is decreased from 30 minutes to 1-2 minutes (small volume), while increasing the resolution. 
	Today, we classify the different CT appliances in three main categories: basic CT, multi-modality and interventional applications, each one with different medical procedures, requirements and hardware constraints. 
	For these applications the common requirements are huge data transmissions, high data processing, and real-time interaction modules. The architecture design for these requirements depends on the medical technique associated.
	
	To understand the complexity of the system in terms of (minimal) resources and data to process, we report an example of a typical clinical CT image. The image-size is about $256 \times 256 \times 64$ voxels, represented in 16 bits. With this resolution one single image is more than 8 GB. If we take the test-set in \cite{Cong1} of 15,022 projections, it could be acquired in less than 10 seconds with high-resolution detectors' system. For transmitting all these data from sensors to reconstruction sub-system, the DMS must implement multi-stream channels, with speed in the order of 10 Gbit/s.

	\subsection{Basic CT} 
	In this category the most common appliances are "cone-beam CT" and "Axial/Helical CT".
	The main scope of these appliances is medical diagnosis. 
	The doctor is interested in a better accuracy with less \mbox{\textit{X-ray dose}} for the patient's safety.
	There are no timing constraints in the reconstruction phase; this scenario is not a real-time reconstruction. Iterative, accurate or deep-learning reconstruction algorithms can be implemented on multi-GPUs, FPGA and multi-FPGA. 
	\emph{Scherl et al.} \cite{dm1} analyse the different hardware architectures between \textit{Cell Broadband Engine Architecture} (CBEA), CPU, GPU and FPGA. 
	From the timing analysis of the back-projection phase in the algorithm FPGA solution achieves the best performance.
	
	An essential task for X-ray dose reduction is real-time \textit{X-ray current update} during data acquisition. The elaboration of the exact update time is provided by a hardware control unit. It coordinates all rotating modules (DMS, X-ray tube, gantry) and the patient's table movement with related timestamps and position (angle), during data acquisition; these tasks must be implemented inside hardware safety modules.

	The main constraint in Helical CT originates from slip-ring technology inside the \textit{gantry} module that imposes several hardware limits: custom protocol communication, simplex inter-communication, and no-direct real-time signals. Therefore, the design should implement a custom hardware/software synchronization protocol between all modules previously mentioned. 
		
	\subsection{Multi-modality Radiology}
	With the advancements in complex technology systems, medicine, supported by bioengineering research, has started to explore new diagnostic procedures and appliances.
	Sometimes, a single radiology technique is not sufficient for tumour diagnosis; 
	In this case various radiological techniques (CT, MRI, Ultrasound) are used at the same time.
	This approach is called "multi-modality": different radiology applications and data are unified under a single appliance.
	
	We found one important common feature and challenge in the multi-modality appliances: different sub-systems require to be coordinated from a common hardware control system. It merges the independent subsystems, and introduces a 'global timestamps' for the various flows of data and post data integration. FPGAs provide a promising solution for these strict requirements.
	The timestamps and synchronization problem in multi-modality are different from basic CT. For multi-modality, we have different independent sub-systems, flows and types of data that are merged.
	
	\subsection{Interventional Radiology}
	The introduction of real-time imaging constraint, in multi-modality and basic CT appliances has changed the medical CT application from a mere diagnosis tool to actually support-surgery. Because of live-image reconstruction of the organ's patient, the surgeon can introduce 'stents' inside the patient's organ, guides catheters and instruments to the exact area, during operation \cite{bm9}. 
	In terms of challenges for hardware design, interventional radiology puts several stringent requirements and constraints. 
	The hard real-time constraint introduces a penalty for image reconstruction accuracy, which is lower in comparison to basic CT. There are huge amounts of data to be processed and stored; the data could be stored in RAM for a single reconstruction but not for a continuous flow of data. Therefore, \textit{data-flow architectures} are the only viable option: Data must be processed as real-time streaming and can only be partially stored. This is called \emph{on-the-fly image reconstruction}.
	
	
	
	\section{CT and FPGA Architecture Model} \label{DevCT}
\begin{figure}[h!]
		\centering
		\includegraphics[width=0.91\linewidth]{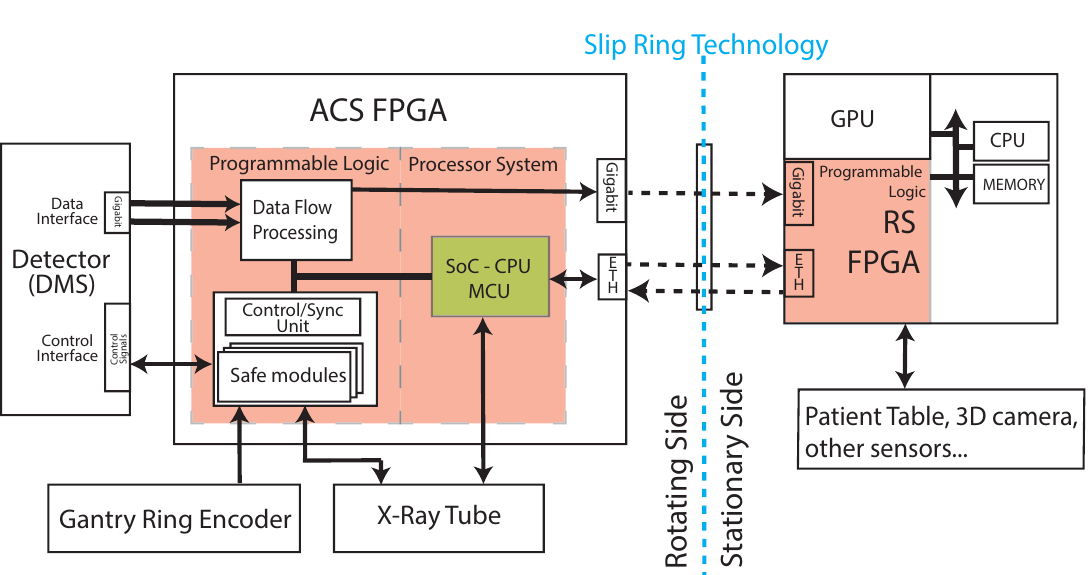}
		\caption{CT-FPGA System Architecture Model}
		\label{fig:systemoverview}
	\end{figure}

 In this section we describe our architectural model with related hardware tasks shown in Fig. \ref{fig:01schema} and \ref{fig:systemoverview}: \textit{Acquisition-Control System FPGA} and \textit{Reconstruction System FPGA}.
	
	\textit{Acquisition-Control System FPGA} (ACS): It is fixed on the rotating gantry for controlling all modules in this group. 
	This FPGA must control and synchronise different units. It handles all data from the detectors' array system, reorders and transmits them to the Reconstruction System FPGA. 
	If an FPGA SoC is selected, it will be able to handle the different tasks of the slave modules through its CPU/$\mu$\textit{C}. Besides, it should implement all real-time controlling modules on the PL part, as shown on the Fig. \ref{fig:systemoverview}. This sub-system implements modules in HDL languages under safety~requirements \cite{dm41}.\\

	\textit{Reconstruction System FPGA} (RS): The RS is fixed on the stationary side, as shown on the right part of Fig. \ref{fig:systemoverview}. It is responsible for receiving data from the ACS FPGA through an optical data transceiver\cite{l2}. It reorders data and processes them for reconstruction. Inside, it may implement data filtering and compression\cite{b52}. The FPGA is put inside the main workstation and is controlled as a slave device (i.e.\ a co-processor). To implement the data processing tasks the FPGA selected should have the following features: different independent clocks (system and recovery clock), a huge amount of DSP, BRAM and DRAM directly connect to the socket or packaged on-board. The number of LUTs are not an issue.
	In some cases we can have more than one FPGA in the reconstruction system unit;
	e.g. in \cite{l4}, the authors propose a multi-FPGA implementation with 4~\textit{Virtex~7}.

		\begin{center}
	\begin{table*}[!ht]
		\centering
		\label{tab:tab2}
		\caption{Hardware Models}
		\begin{tabular}{|c|c|c|}
			\hline
			\textbf{FPGA sub-sys.}         & \multicolumn{1}{c|}{\textbf{ACS FPGA}}                                                                      & \multicolumn{1}{c|}{\textbf{RS FPGA}}                                              \\ \hline
			\textbf{FPGA type}             & System on Chip (PS + PL part)                                                                               &  \begin{tabular}[c]{@{}c@{}} FPGA, Accelerators, multi-FPGA, Heterogeneous Architecture SoC\cite{xilinxACA1} \end{tabular}           \\ \hline
			\textbf{Hardware tasks}        & \begin{tabular}[c]{@{}c@{}}Control, Synchronisation,  Data transmission \end{tabular}                                                               &  \begin{tabular}[c]{@{}c@{}} Data Transmission,  Processing \& Image Reconstruction \end{tabular}                          \\ \hline
			\textbf{Research Challenges} & \begin{tabular}[c]{@{}c@{}}
				Synchronization protocols, Safety isolated\\ modules\cite{dm41}, Data acquisition\cite{l8},\\ Compression\cite{b52} and 
				Communication\cite{l2} \end{tabular} &  \begin{tabular}[c]{@{}c@{}} Memory access patterns 
				(based on algorithm)\cite{l3,l4,Mart0},\\ Custom architecture and custom data types\cite{dm1}\\ \cite{l3,l4}\cite{Cong1,l6,l7,l8} \end{tabular}\\ \hline
			\textbf{Programming languages} & IP Block, HDL\cite{dm41} \cite{l8}                                                                                               & \begin{tabular}[c]{@{}c@{}} OpenCL\cite{Mart0}(exploring), HLS\cite{l3}\cite{l4}, IP Block \cite{l3}, HDL\cite{l7}     \end{tabular}                       \\ \hline
			\textbf{Altera System\cite{dm0}\cite{l1}}         & Stratix 10 SoC                                                                                              & Stratix10 SoC                                                                      \\ \hline
			\textbf{Xilinx System\cite{xilinxCT}}         & Zynq 7000 SoC,  Zynq Ultrascale+ SoC                                                                        &\begin{tabular}[c]{@{}c@{}} Zynq Ultrascale+ SoC, Virtex Ultrascale+, Versal ACAP\cite{xilinxACA1} \end{tabular}                             \\ \hline
		\end{tabular}

	\end{table*}
\end{center}
	\section{Architectures \& Programming Models} \label{sect5}
	In this section, we report others \textit{architectural models}. Furthermore, we explore different architectures for image reconstruction and their programming models from literature.\\

	\paragraph{CT-FPGA, System Architecture}
	We compare our classification with the solution proposed by Intel-Altera\cite{dm0} and Xilinx \cite{xilinxCT}. They show the flow of data from sensors to the reconstruction unit, from the hardware design layer. In Intel-Altera system\cite{dm0}, there are 3 devices: Data Acquisition Card, Data Consolidation Card, Data Processing Card.
	For exploring the medical processing imaging and image-guided surgery, Altera proposes in \cite{l1} a design framework with 18 video functions based on a streaming interface. 
	Instead, Xilinx \cite{xilinxCT} divides the CT appliance in 4 sub-systems:\textit{ HV Supply Control}, \textit{Data Acquisition \& Gantry Control}, \textit{Image Reconstruction} and \textit{System Sequencer}.
    For the reconstruction algorithm, Xilinx proposes "Versal ACAP"\cite{xilinxCT, xilinxACA1}, a new heterogeneous architecture with FPGA, CPU and Engine architectures.\\ 	

	\paragraph{CT-FPGA, Reconstruction Architectures} \label{sect6}
	From hardware point-of-view, we are not interested in exploring every single algorithm with its implementation, since the design can easily be explored with HLS and OpenCL. Rather, the main focus is on the classification of different approaches, in terms of parallelism, pipeline, custom data-types and memory usage.

	\emph{Robinson et al.} \cite{l3} design an architecture for a CT segmentation-algorithm on FPGA; this is based on HLS programming language. They explore the different memory access techniques on Zynq-7000 SoC: the Accelerator Coherency Port (ACP) and the AXI FIFO Interfaces (AFI) with Simple DMA and Scatter-Gather DMA, with and without coherency. They found out that ACP with simple DMA is the best memory interface for CT segmentation-algorithms.	
	\emph{Martelli et al.} in \cite{Mart0} apply the OpenCL GPU model on FPGAs, for 3D CT back-projection step in an iterative algorithm. The Intel FPGA SDK for OpenCL offers two kernel categories: NDRange and Single Work-Item. The authors explore both for taking advantage of memory coalescing. The FPGA, compared to GPU, doesn't have any fixed memory model, so they can improve irregular paths inside the algorithm. Furthermore, the OpenCL compiler for FPGA can implement the Shift Register Pattern mechanism, that increases the parallelism between each iteration, improves the throughput and reduces the memory accesses and the execution time. OpenCL compiler doesn't offer the same optimization of HLS and HDL, but it allows exploring new heterogeneous architecture and manages them, with unique programming~model.

	\emph{Choi and Cong} in \cite{l4} present an architecture for Expectation Minimization (EM) algorithm; it is an iterative low-dose 3D reconstruction algorithm. They improve the memory access, bank conflicts and data usage for increasing parallelism \cite{Cong1}. Their design, implemented with HLS, is based on pipelining of different Processing Element (PEs). This work highlights the possibility to use multi-FPGA and BRAMs optimization. For each iteration of the algorithm in their architecture, they decrease the DRAM (off-chip) data transfer from 974 GB to 17.6 GB. Their execution is based on BRAM optimization that transfers 973 GB per iteration.
	
	With Interventional CT and on-the-fly reconstruction, real-time requirements and data-flow architectures \cite{l6} became an \textit{implementation issue} and a \textit{research trend} \cite{l7, l8}. The hard real-time constraints implied a custom optimization that determines an inversion of the programming model trends, from HLS back to HDL.
	\emph{Dandekar et al.} in \cite{l7} present a reconfigurable architecture for real-time preprocessing of intra-operative 3D images for interventional radiology. They highlight the impact of latency in their application with a streaming architecture. The median filtering and anisotropic diffusion filtering are based on neighbourhood voxels, that are used for implementing a custom brick-caching schema. This improves the memory performance in the architecture. 
	One of the recent important works comes from \emph{Korcyl et al.} in \cite{l8}; they build real-time tomographic data processing on FPGA SoC devices. They propose a system capable to reconstruct images on-the-fly.
	They design the whole system from the detector's scanner to the reconstruction unit. The complete reconstruction system is based on a single FPGA board that processes the image and stores it in real-time. The architecture is composed of 8 parallel pipelines that acquire data to scan with gigabit channels. Inside single-chip, they de-coupled the data, process them and display the images to the doctor, without any external memory access.
		\section{Summary}
	In this paper we analyse different architectural models and reconstruction architectures in literatures. For each architecture, we highlight the improvements proposed, and the programming languages used for the different scopes and medical techniques. We summarise this analysis in the Table~\ref{tab:tab2}. Moreover, through this vertical exploration of challenges and trends, we provide an architecture model of FPGA radiology applications, from medical to architectural layer. In particular, we cover recent trends of deploying FPGAs in 
	the state-of-the-art and highlight important directions of research. FPGAs are the only architectures able to combine all real-time tasks inside one single system.
	Over the exploration of the single FPGA, the design challenges and trends lead to explore new heterogeneous architectures, in which we can use GPUs and FPGAs with different programming models (HDL, HLS, OpenCL), for the different paths and step of the reconstruction~algorithm.
	    \section*{Acknowledgement}	
	The work of this paper is funded by the Federal Ministry of Education and Research within the project ’KIDs-CT’ under grant number ’13GW0229A’.

\end{document}